\documentclass[aip,amsmath,amssymb,reprint]{revtex4-1}

\usepackage{graphicx}
\usepackage{dcolumn}
\usepackage{amsmath}

\newcounter{MD}
\newcommand*\MD%
{%
\ifnum\theMD>0%
{MD}\fi%
\ifnum\theMD=0%
{Molecular Dynamics (MD) \setcounter{MD}{1}}\fi%
}

\newcounter{SI}
\newcommand*\SI%
{%
\ifnum\theSI>0%
{SI}\fi%
\ifnum\theSI=0%
{Supplementary Information (SI) \setcounter{SI}{1}}\fi%
}

\begin{document}


\title{Crosstalk Accelerated Self-Limiting Assembly} 



\author{Andrew Bo Xiong Lasher}
\affiliation{Assets High School, Honolulu, HI, 96817}
\affiliation{Electrical and Computer Engineering, Worcester Polytechnic Institute, Worcester, MA, 01609}

\author{Gregory Snyder}
\affiliation{Mechanical Engineering, University of Hawai`i at Mānoa, Honolulu, HI, 96822}

\author{Chrisy Xiyu Du}
\email[]{xiyudu@hawaii.edu}
\affiliation{Mechanical Engineering, University of Hawai`i at Mānoa, Honolulu, HI, 96822}

\date{\today}

\begin{abstract}
Rapidly and correctly assembling materials remains a challenge in today’s soft materials design. While fully addressable building blocks can ensure the correct final complex structure, the number of distinct interactions can severely slow the assembly, making it impossible to reach the desired assembled state. Here, we show how to use crosstalk, or nonspecific interactions, in a minimal patchy particle model to accelerate the assembly of self-limiting structures. In most research on programmable assembly, researchers aim to reduce crosstalk to a minimum, as it can lead to undesired structures and reduce the yield of the target structure. However, we find that a moderate amount of crosstalk can accelerate the assembly process without sacrificing assembly yield. Using molecular dynamics self-assembly simulations and theoretical calculations, we show that all levels of crosstalk increase the on-target bond-binding rate in the initial assembly stage and identify the crossover point at which crosstalk begins to affect desired-structure yield.
\end{abstract}


\maketitle 

\section{Introduction}
Programmable assembly \cite{cademartiri2015programmable, jones2015programmable, kahn2022designer} relies on the ability to design as many distinct building block interactions as possible. Advances in programmable materials synthesis platforms such as DNA origami \cite{liu2016self, ong2017programmable, hayakawa2022geometrically}, \emph{de novo} proteins \cite{huang2016coming, chen2019self, pillai2024novo}, and magnetic handshake materials \cite{niu2019magnetic, du2022programming, liang2025magnetic} demonstrate intricate assembled structures built using these specific interactions. Alongside experimental advances, theoretical frameworks also elucidate the design principles and the range of structures and functional materials that can be achieved by fully controlling the binding-energy matrices of these building blocks \cite{murugan2015multifarious, osat2023non, du2022programming, bohlin2023designing, hubl2026polyhedral}. Among these advancements, one major theme is to understand how the given amount of crosstalk bounds the structure complexity level \cite{huntley2016information, du2022programming}, mitigate the effect of crosstalk by changing building block concentration \cite{murugan2015undesired}, or to reduce crosstalk through advances in materials synthesis \cite{shirt2026optimising}. 

At the same time, a key challenge in programmable assembly is assembling materials as fast as possible while maintaining final-product quality \cite{jacobs2016self, gartner2022time, perlmutter2015mechanisms, tan2014visualizing, whitelam2015statistical, newton2015rotational}. Often, as the complexity of the building-block set or the final structure increases, reaching the desired structure can take weeks \cite{lin2017clathrate, ong2017programmable}. Researchers have developed different strategies to overcome this slowdown in assembly speed, both in equilibrium \cite{wei2024hierarchical, benoist2025resolving, holmes2025hierarchical} and out of equilibrium \cite{bisker2018nonequilibrium, nag2024driven, hubl2026simultaneous}.

One less-explored approach is to introduce crosstalk or nonspecific binding into programmable assembly deliberately. Nonspecific interactions are ubiquitous in nature and are important in biological materials assembly \cite{seyforth2025underappreciated, ilan2023making, pilpel2011noise}. Virus shells use both specific and nonspecific binding to assemble quickly while maintaining the correct conformation \cite{katen2009thermodynamics, perlmutter2015mechanisms, hagan2014modeling}. It has also been reported that, in bulk assembly, weak nonspecific interactions can facilitate assembly \cite{Haxton2013Hierarchical}. However, no systematic investigation has examined how to take advantage of crosstalk to facilitate assembly.

\begin{figure}
    \centering
    \includegraphics[width=0.48\textwidth]{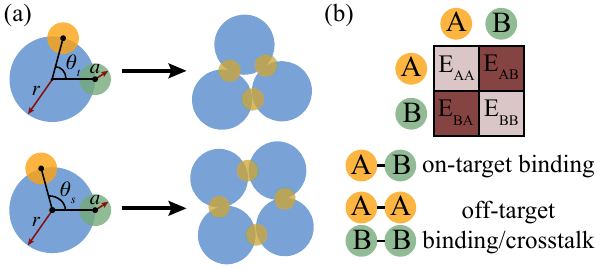}%
    \caption{(a) Overview of the patchy particle model. The patchy particle shape is characterized by three parameters: the body particle (blue) radius $r$, the patch (orange and green) radius $a$, and the patch opening angle $\theta$. For all patchy particles simulated in this paper, $r=1.0$, $a=0.37$, and $\theta_t=75^\circ$ for triangle-forming particles and $\theta_s=105^\circ$ for square-forming particles. (b) Binding energy matrix for patch type $A$ (orange) and patch type $B$ (green). In our model, we consider $A-B$ bonds on-target binding because they promote self-closing structures. In contrast, we consider $A-A$ and $B-B$ bonds off-target binding/crosstalk because they promote bulk structure formation.}\label{Fig:model}%
\end{figure}

Here, we use a minimal patchy particle model (Fig.~\ref{Fig:model}) that can assemble into triangles and squares to show how crosstalk affects self-assembly speed. In particular, we performed \MD\ simulations with varying crosstalk levels and analyzed the assembly speed of both the desired structure and the on-target bond. We first show that crosstalk generally promotes bond formation, though the number of on-target bonds in high-crosstalk systems quickly plateaus. We then use information-capacity calculations to identify the optimal crosstalk without lowering assembly yield. Lastly, we increase the number of distinct binding sites to show that the same crosstalk design rule holds for a more complex system.

\section{Methods}
\subsection{Patchy Particle Model}
In this paper, we use the same patchy particle model (see Fig.~\ref{Fig:model}(a)) that was introduced by \citet{king2024programming} and extended by \citet{snyder2025patchy}. The geometry of the patchy particle is defined by three parameters: $r$, $a$, and $\theta$, representing the body-particle radius, the patch radius, and the patch opening angle, respectively. The body particle interacts with itself via the Weeks-Chandler-Andersen (WCA) potential \cite{weeks1971role} to mimic hard-sphere interactions, while the patches obtain their attraction from the Morse potential \cite{morse_diatomic_1929}.

WCA Potential is defined as:
\begin{equation}
    U_{\text{WCA}}\left(r\right)=\begin{cases}
    4\epsilon\left[\left(\frac{\sigma}{r}\right)^{12}-\left(\frac{\sigma}{r}\right)^{6}\right]+\epsilon & r<r_{\text{cut}},\\
    0 & r\geq r_{\text{cut}}, 
\end{cases}
\end{equation}
where $\sigma$ sets the diameter of the particles interacting via the WCA potential. In our model, we set the body particle radius $r=1$, resulting in $\sigma=2$. A correct $r_{\text{cut}}$ ensures continuity of force and energy during the simulation; we set $r_\text{cut}=\sigma\times2^{1/6}$. We set $\epsilon=1$ for all simulations.

Morse Potential is defined as:
\begin{equation}
    U_\text{Morse}=D_0[\exp(-2\alpha(r-r_0))-2\exp(-\alpha(r-r_0))], 
\end{equation}
where $D_0$ represents the binding energy strength between the patches. In our simulation, we set $D_0=17$ for all on-target bindings ($E_{AB}$ in Fig.~\ref{Fig:model}(b)) and vary the value of $D_0$ between $0-17$ for all off-target bindings ($E_{AA}$ and $E_{BB}$ in Fig.~\ref{Fig:model}(b)). $r_0$ sets the location of the Morse potential minimum. Since we designed our patches to interact by complete overlap, $r_0=0$ in our model. Lastly, $\alpha$ represents the range of the attractive interaction, from which we can derive an effective patch size for a given $\alpha$ value \cite{snyder2025patchy}. We set $\alpha=7.0$ for the Morse potential, corresponding to an effective patch size of $a=0.37$. 

Lastly, we set $\theta=75^\circ$ for triangle-forming patchy particles and $\theta=105^\circ$ for square-forming patchy particles. These parameters, together with the $\alpha$ values, are based on the inverse-design results from \citet{snyder2025patchy}. We chose these parameter values for the patchy particle model because they yield the best equilibrium self-assembly behavior.

\begin{figure}
    \centering
    \includegraphics[width=0.48\textwidth]{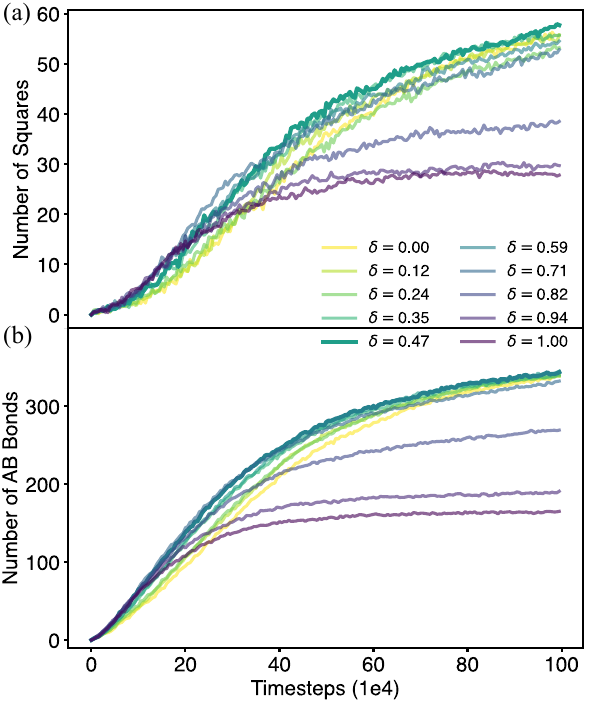}%
    \caption{(a). Number of square clusters formed over time for different crosstalk percentages ($\delta$). We plot only the first $1,000,000$ timesteps of the simulation trajectories to highlight growth rates as a function of $\delta$. Every curve is averaged over 10 independent simulations. (b). Number of $AB$ bonds formed over time for different $\delta$.}\label{Fig:square_data}%
\end{figure}

\subsection{Simulation, Analysis and Data Management Details}
We perform self-assembly simulations using \texttt{HOOMD-blue} \cite{Anderson2020HOOMDblue, Nguyen2011RigidBody, Glaser2020Pressure}. For all simulations, we set the area fraction to be $0.2$ to mimic a dilute environment similar to many biological systems. We set $k_BT=1.0$ ($k_B$ is the Boltzmann constant), $dt=1\times10^{-3}$ with $5,000,000$ timesteps in a system of $N=400$ particles. We chose these simulation parameters to match the inverse-design results in \citet{snyder2025patchy}. \texttt{freud} \cite{freud2020} was used to analyze the simulation trajectories and \texttt{signac} \cite{signac_commat, signac_scipy_2018} was used to manage the simulation workspace.

\section{Results}
\subsection{Square Assembly}
Fig.~\ref{Fig:square_data}(a) shows the evolution of the number of squares formed with different levels of crosstalk $\delta$ ($\delta=E_{AA}/E_{AB}=E_{BB}/E_{AB}$). We used the \texttt{Cluster} module in \texttt{freud} to count the number of squares formed. 10 independent simulations were performed for each $\delta$ to control stochastic fluctuation. The plotted curves are an average over the 10 simulations. Although we ran the simulation for $5,000,000$ timesteps to ensure equilibrium, we plot only the first $1,000,000$ timesteps to highlight the initial growth stage. We provide the complete trajectories in the \SI. In Fig.~\ref{Fig:square_data}(a), we observe rapid growth of finite squares in the first $600,000$ timesteps. In particular, the highest overall growth rate occurs between a $\delta$ value of 0.47 and 0.59. Additionally, in the initial stage of the self-assembly process (the first $100,000$ timesteps), systems with no crosstalk have the slowest growth rate, while systems with the highest crosstalk have the fastest growth rate but reach a plateau quickly. This observation suggests a general rule about crosstalk: if you do not account for correct assembly, systems with more crosstalk allow building blocks to explore self-assembled configurations faster.

Although we selected parameters that promote square formation, competing undesired structures such as triangles, pentagons, or hexagons (see Fig.~\ref{Fig:traj}) still influence the final number of squares formed. To further investigate the role of crosstalk in on-target bond formation, we also compute the number of on-target ($AB$) bonds formed throughout the simulation. Fig.~\ref{Fig:square_data}(b) plots the number of $AB$ bonds formed for the first $1,000,000$ timesteps averaged over 10 independent runs. We see that at the initial stage, higher crosstalk yields a higher growth rate, though the number of $AB$ bonds in very high-crosstalk systems saturates quickly. In contrast, in low- and medium-crosstalk systems, the number of $ AB$ bonds converges closer to 400, the total number of possible $AB$ bonds in the system.

\begin{figure}
    \centering
    \includegraphics[width=0.48\textwidth]{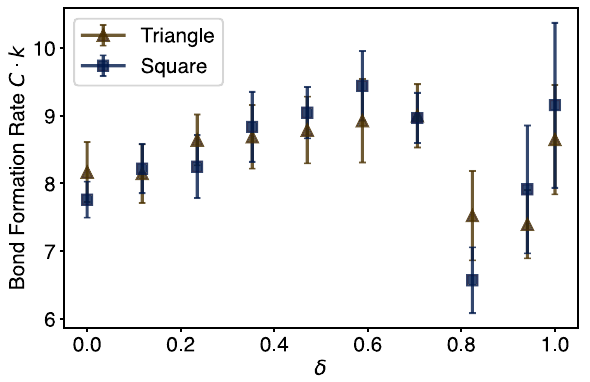}%
    \caption{Bond formation rate for different $\delta$ values, and we see a drop at $\delta = 0.71$.}\label{Fig:bond}%
\end{figure}

In order to systematically examine the bond formation kinetics with respect to $\delta$, we fit a curve
\begin{equation}\label{eq:fit}
    N_{b}(t) = C(1-e^{-kt})
\end{equation}
using nonlinear least squares to the measured bond formation data. In Eq.~\ref{eq:fit}, $N_{b}(t)$ is the number of $AB$ bonds formed at time $t$, $C$ is the total number of bonds at equilibrium, and $k$ is the bond-formation rate. Fig.~\ref{Fig:bond} shows the early-time bond formation rate $C\cdot k$ as a function of $\delta$. We performed a least-squares fit to all 10 independent runs and plotted the mean rate and standard deviation. From Fig.~\ref{Fig:bond}, we see a steady increase in the bond formation rate until $\delta$ reaches 60\% of the on-target binding. Bond formation rate then drops abruptly, and increases again for $\delta> 80\%$. Based on the simulation trajectory analysis, target square clusters are no longer the dominant structure formed, indicating a regime change during self-assembly, which might explain the rate increase.

\subsection{Triangle Assembly}
We further test our hypothesis by investigating whether a similar crosstalk-accelerated assembly occurs for triangle self-assembly. Although triangle and square clusters have the same topology, differences in mechanical stability (triangles are rigid while squares are floppy) might affect self-assembly kinetics \cite{snyder2025patchy}. Keeping all simulation procedures the same except for the patch opening angle ($75^\circ$ instead of $105^\circ$), we performed the same analysis on the triangle assembly simulations. Fig.~\ref{Fig:bond} shows the fitted bond formation rate for triangle simulations, and we note a similar trend compared to the square simulations. 

\begin{figure}
    \centering
    \includegraphics[width=0.48\textwidth]{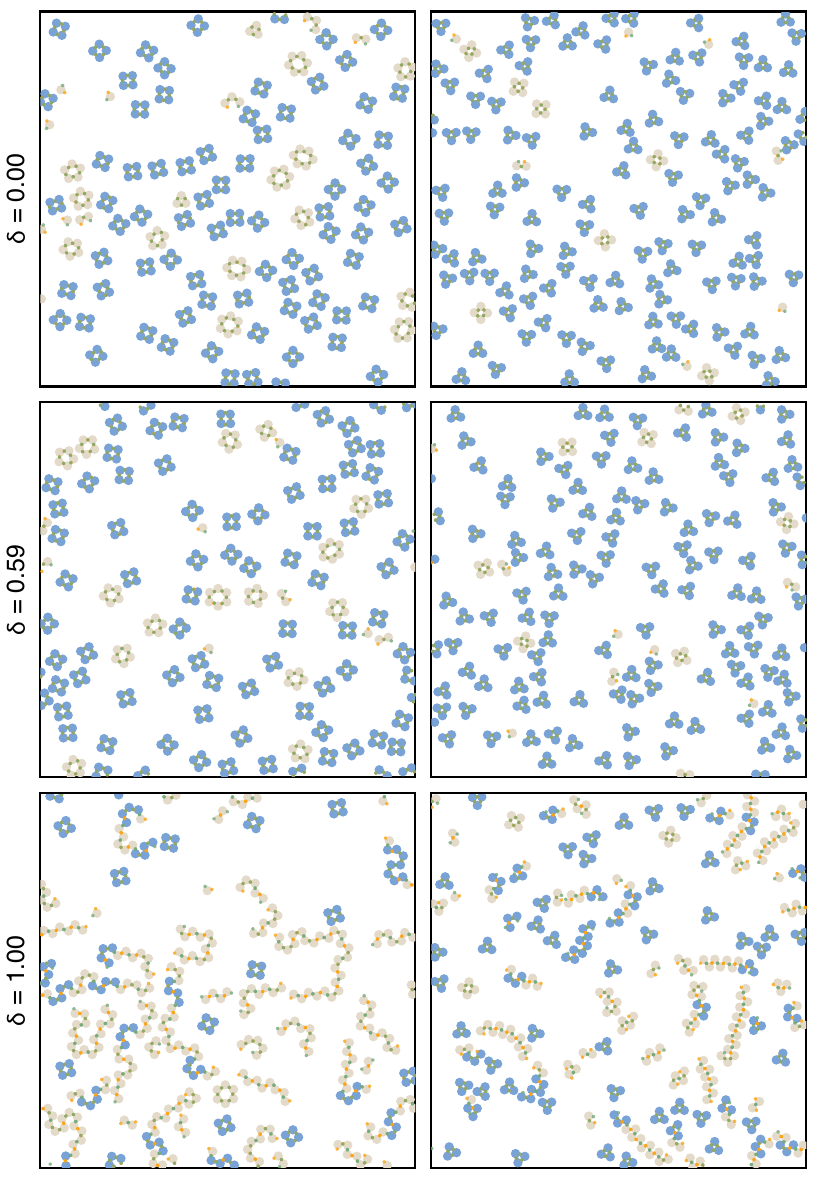}%
    \caption{Simulation snapshots (left: square; right: triangle) after the full $5,000,000$ timesteps for $\delta = \{0.00, 0.59, 1.00\}$. For the first two $\delta$ values, the final assemblies differ little, while for $\delta = 1.00$, most formed structures are bulk polymers, as at this level of crosstalk, the three bond types offer no distinguishing power.}\label{Fig:traj}%
\end{figure}

Fig.~\ref{Fig:traj} shows the simulation snapshot after 5,000,000 timesteps for both square and triangle assembly simulations. Based on the simulation snapshot, the final states of the systems for $\delta=0.00$ and $\delta=0.59$ are indistinguishable, consistent with the previous analysis of the number of desired structures and on-target bonds formed. Moderate crosstalk did not alter desired structure formation. The final state of the system for $\delta=1.00$ shows a distinct difference in the final assembled structures (bulk polymers instead of self-limiting structures), due to the lack of distinguishability between on-target and off-target bonds. 

\subsection{Information Capacity}
The results for both triangle and square assemblies show that crosstalk generally accelerates bond formation. However, at high crosstalk, off-target bonds start competing with on-target bonds, resulting in lower yield or formation of undesired structures. In Fig.~\ref{Fig:bond}, we see that the assembly rate increases with crosstalk until a critical point, after which the system enters a different assembly regime. For the two examples above, the critical point is at around $\delta=0.6$. Would a 60\% crosstalk compared to on-target binding work for all other systems? Can we predict the optimal crosstalk level to accelerate self-assembly without jeopardizing yield?

\begin{figure}
    \centering
    \includegraphics[width=0.48\textwidth]{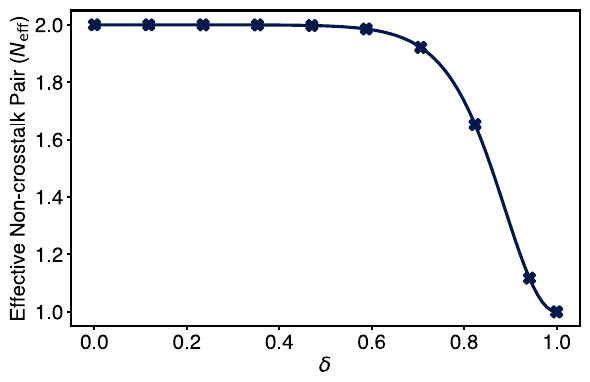}%
    \caption{Number of effective non-crosstalk patches ($N_\text{eff}$) as a function of $\delta$. The markers represent the $\delta$ values we tested in simulation.}\label{Fig:info}%
\end{figure}

One way to quantify the effectiveness of a set of binding sites is to use the ideas from information theory. \citet{huntley2016information} proposed a theoretical framework to measure and compare the effectiveness of different sets of building blocks with different crosstalk levels for a self-assembly task (the amount of information encoded). In particular, we can calculate the number of effective non-crosstalk binding sites for a system with crosstalk based on the following equations:
\begin{align}
I(X;Y) &= \sum_{x_i\in X,y_j\in Y}p(x_i,y_j)\log\frac{p(x_i, y_j)}{p(x_i)p(y_j)} \label{eq:info} \\
N_\text{eff} &= \exp(I(X;Y))
\end{align}
Here, $I(X; Y)$ is the system's information capacity in bits. By taking the exponential of $I(X; Y)$, we convert the system's information capacity into a physically meaningful quantity: the number of effective non-crosstalk binding sites $N_\text{eff}$. 

In Eq.~\ref{eq:info}, $X$ and $Y$ represent the sets of lock and key bindings. In our case, patch $A$ is the lock (key) for patch $B$ and vice versa, which is the on-target binding, while patch $A$ and $B$ binding to themselves is the off-target binding. We can then construct a set of $2\times2$ binding energy matrices ($E$) for different $\delta$ values similar to the illustration in Fig.~\ref{Fig:model}(b) and compute the respective probabilities $p(x_i, y_j)$ using the equation:
\begin{equation}
p(x_i, y_j) = \exp(-\beta E_{ij})/Z,
\end{equation}
where $\beta$ is the inverse thermal energy and $Z$ is the partition function. In our case, $\beta=1.0$, as all simulations are performed at $k_\text{B}T=1.0$.

\begin{figure*}[t]
    \centering
    \includegraphics[width=0.95\textwidth]{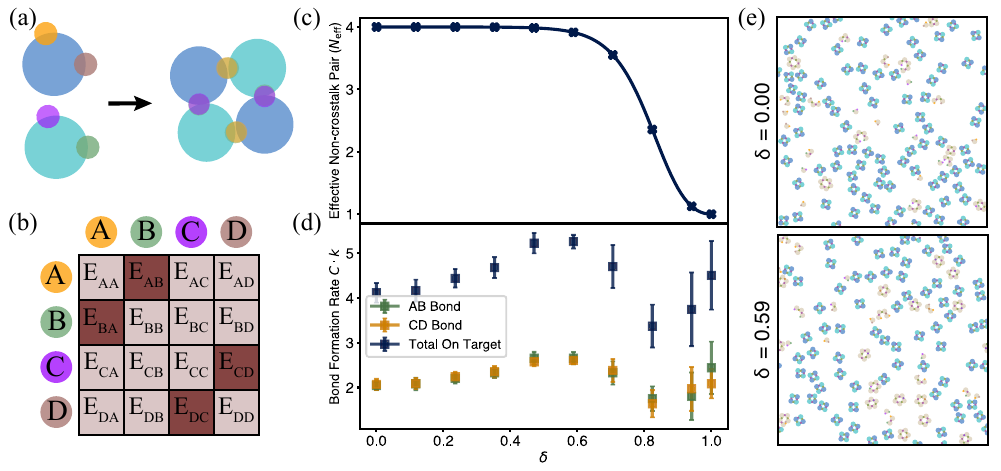}%
    \caption{(a). Patchy particle design with four patch types for square assembly. To form a square, we need two types of patchy particles: one with patch types $A$ and $D$, and the other with patch types $C$ and $B$. The patch location is important to ensure correct assembled structure geometry. (b). Binding energy matrix for the four-patch-type design. Here, $AB$ and $CD$ are the on-target bonds, while all other bond types are off-target. (c). Number of effective non-crosstalk patches ($N_\text{eff}$) as a function of $\delta$. The markers represent the $\delta$ values we tested in simulation. (d). Bond formation rate for $AB$, $CD$, and all on-target bonds. (e). Simulation snapshots after the full $5,000,000$ timesteps for $\delta = \{0.00, 0.59\}$.}\label{Fig:multi}%
\end{figure*}

Fig.~\ref{Fig:info} shows the number of effective non-crosstalk patches ($N_\text{eff}$) as a function of $\delta$. As $\delta$ increases, $N_\text{eff}$ stays close to 2 for a while before dropping sharply after crosstalk reaches $60\%$. At $\delta=1.0$, $N_\text{eff}$ also reaches 1, indicating that patch types $A$ and $B$ are indistinguishable and behave like the same type of binding site, consistent with the simulation results. This sharp drop at $\delta\approx0.6$ aligns with the self-assembly result stated above. $N_\text{eff}$ shows that when $\delta<0.6$, the system loses no information and self-assembly speed can benefit from crosstalk without penalty.

Combining the simulation analysis and the information capacity calculation, we uncover a simple design rule to accelerate self-assembly speed. We want to increase crosstalk as long as it does not destroy the information in the system; in our paper’s setup, crosstalk can reach up to $60\%$ of on-target binding.

\subsection{Four-species System}
To put this design rule to the test, we propose a new self-limiting system with four different patch types (see Fig.~\ref{Fig:multi}(a)). In this new system, we have two types of patchy particles, and to form a square, the two types must arrange in a checkerboard pattern. Patchy particle type 1 (darker blue) has two patches of type $A$ and $D$, while patchy particle type 2 (lighter blue) has two patches of type $B$ and $C$. $AB$ and $CD$ are the on-target bonds, while every other bond type is off-target. The design ensures that this is the only configuration for a square. 

Using the binding energy matrix in Fig.~\ref{Fig:multi}(b), we can compute $N_\text{eff}$ as a function of $\delta$. Fig.~\ref{Fig:multi}(c) shows a similar curve compared to Fig.~\ref{Fig:info}, with a steeper decrease in $N_\text{eff}$ after $\delta$ reaches more than 0.6. For $\delta<0.6$, crosstalk does not affect $N_\text{eff}$, indicating that the bond formation rate is highest at $\delta\approx0.6$. Fig.~\ref{Fig:multi}(d) confirms our hypothesis, as we see a decrease in bond formation rate when $\delta>0.6$. Importantly, we plotted the bond formation rates of $AB$ and $CD$ bonds separately, as well as the total on-target bonds. We note almost no difference between the rates of $AB$ and $CD$ bonds, consistent with the building-block design. 

\section{Discussion}
In many attempts to design building-block interactions for programmable assembly, researchers emphasize ways to reduce crosstalk among different species to avoid forming undesired structures, as one incorrect bond can destroy the possibility of the correct final structure. However, in a dilute system, a moderate amount of crosstalk increases the chance of building blocks finding each other, increasing the bond-formation rate and accelerating assembly. Thus, two factors compete during assembly. On one side, we want crosstalk to increase the likelihood of particle colision; on the other side, crosstalk increases the chance of incorrect bonds forming. Considering both factors, the system's information capacity lets us predict the transition point between the two regimes without large-scale parameter sweeps, completing the design rule for crosstalk for fast self-assembly.

Although this study focused on self-limiting assembly, we believe this design rule to accelerate assembly speed can be easily extended to bulk structure assembly. However, a more detailed analysis of the self-assembly pathway may be needed to ensure that changing the crosstalk level does not create a new pathway. For example, in our four-patch-type design, creating a checkerboard assembly for the desired structure removed two of the largest competing structures, triangles and pentagons, as a by-product, compared to the two-patch-type example. In the two-patch-type example, triangles and pentagons can form with on-target bonds only, whereas in the four-patch-type example, triangles and pentagons are possible only with off-target bonds. In the four-patch-type example, triangles and pentagons are forbidden because we need equal numbers of type 1 and type 2 particles to complete binding. However, with moderate crosstalk, triangles and pentagons are no longer forbidden, resulting in a slightly lower yield of squares, though these structures are still less than in the two-patch-type system. Suppressing competing structures was not the design goal when constructing the four-patch-type system, but it opens a new route for precision control of assembly size.

Another important thing to point out is the specific self-assembly procedures we used in this study. We chose a system that is not too dense (0.2 area fraction), an on-target binding energy ($E = 17k_\text{B}T$), and a simulation temperature ($k_\text{B}T = 1.0$) that is not too high to avoid structure formation and not too low for the system to stay in kinetic traps. We choose this parameter set based on the inverse-design result of \citet{snyder2025patchy}, allowing us to observe a clean crosstalk effect. Interestingly, the information capacity equation (Eq.~\ref{eq:info}) has an implicit temperature dependence ~\cite{du2022programming}. At higher temperatures, the drop with respect to crosstalk is faster. This is because, at higher temperatures, the probability of off-target bond formation approaches that of on-target bond formation faster than at lower temperatures. However, in a realistic setting, both bonds are less likely to form because of greater thermal fluctuations. Similarly, at lower temperatures, the drop in information capacity with respect to crosstalk slows, as the probability ratio between on-target and off-target bond formation increases. However, at lower temperatures, once an off-target bond forms, it is less likely to break, leading to a kinetic trap. Thus, choosing an appropriate energy scale is important to apply the information capacity argument. 

Lastly, another interesting observation is the difference in bond formation rates between the 2-patch and 4-patch systems. On average, the 4-patch system's rate is half that of the 2-patch system. This behavior aligns with observations in other work when increasing the number of species in self-assembly \cite{hayakawa2024symmetry}. However, by allowing crosstalk, we increased the rate by $25\%-30\%$, opening a new venue to overcome the drop in assembly rate as the number of building-block species increases. 

\section{Conclusion}
In this paper, we conducted a detailed study using a minimal patchy particle model to demonstrate the effect of crosstalk on equilibrium self-limiting assembly. We found that crosstalk generally promotes faster bond formation, increasing assembly speed. Additionally, using information theory, we provide a simple design rule to identify the optimal amount of crosstalk without altering self-assembly yield or introducing undesired structure formation. This simple design rule proved robust in a system with an increased number of building-block species. The paper's findings challenge the notion that ``crosstalk is bad'' in programmable assembly, prompt us to rethink limitations when designing a set of binding interactions, and open new avenues to overcome assembly slowdown.

\begin{acknowledgments}
This work was supported by the National Science Foundation Grant DMR-2418928 and Assets' Mentorship Program.
\end{acknowledgments}

\bibliography{bibliography}

\end{document}



\title{Crosstalk Accelerated Self-Limiting Assembly - Supplementary Information} 



\author{Andrew Bo Xiong Lasher}
\altaffiliation{Electrical and Computer Engineering, Worcester Polytechnic Institute, Worcester, MA, 01609}
\affiliation{Assets High School, Honolulu, HI, 96817}

\author{Gregory Snyder}
\affiliation{Mechanical Engineering, University of Hawai`i at Mānoa, Honolulu, HI, 96822}

\author{Chrisy Xiyu Du}
\email[]{xiyudu@hawaii.edu}
\affiliation{Mechanical Engineering, University of Hawai`i at Mānoa, Honolulu, HI, 96822}

\date{\today}

\pacs{}

\maketitle 

\begin{figure}
    \centering
    \includegraphics[width=0.8\textwidth]{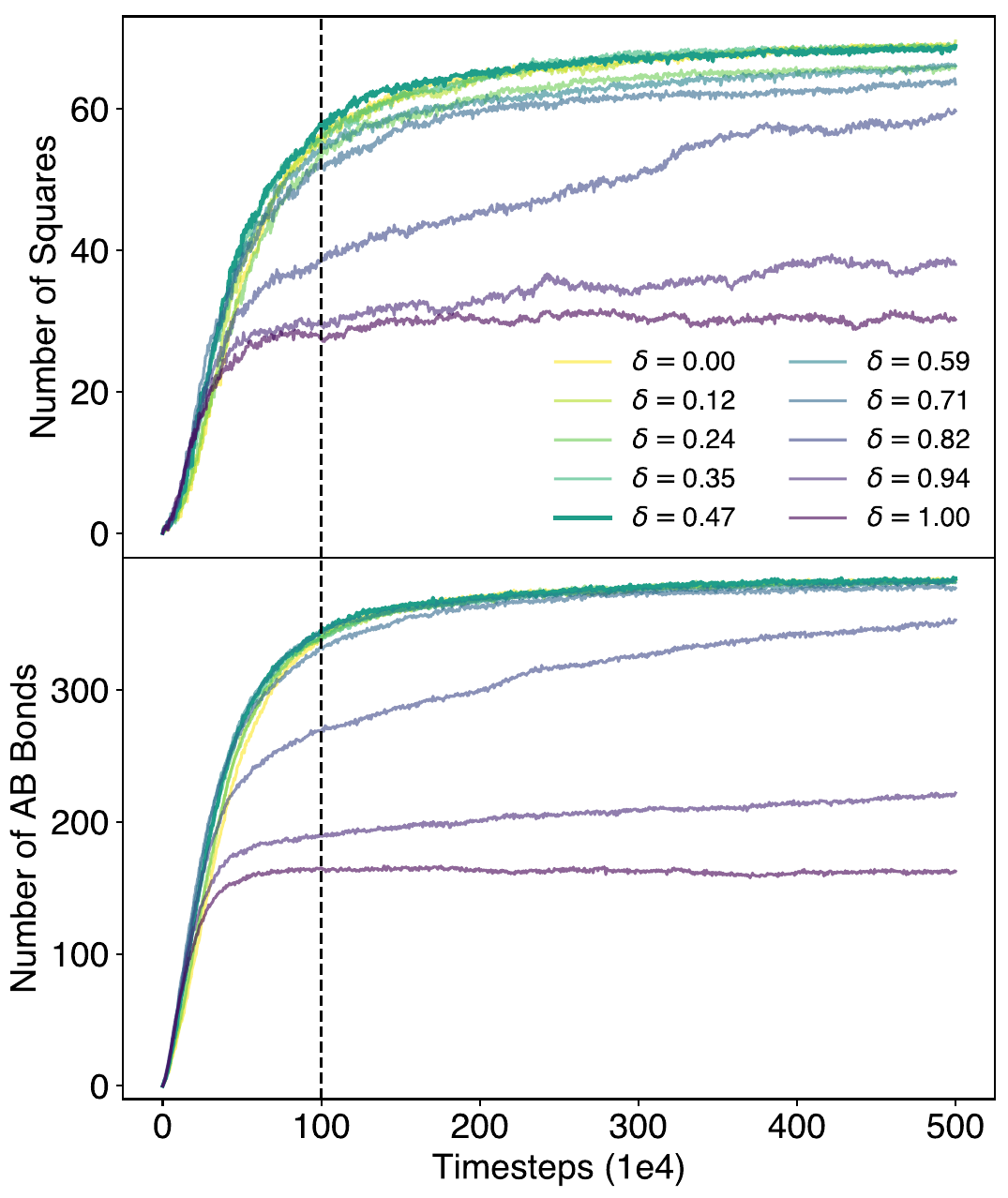}%
    \caption{\textbf{Number of squares and $AB$ bond formed over $5,000,000$ steps.} The simulations ran for $5,000,000$ steps to ensure equilibrium, and the vertical dashed line marks $1,000,000$ steps, where the dynamics of the first $1,000,000$ steps are presented in the main text. The most rapid growth occurs in the first $1,000,000$ steps. \label{square}}%
\end{figure}

\begin{figure}
    \centering
    \includegraphics[width=0.8\textwidth]{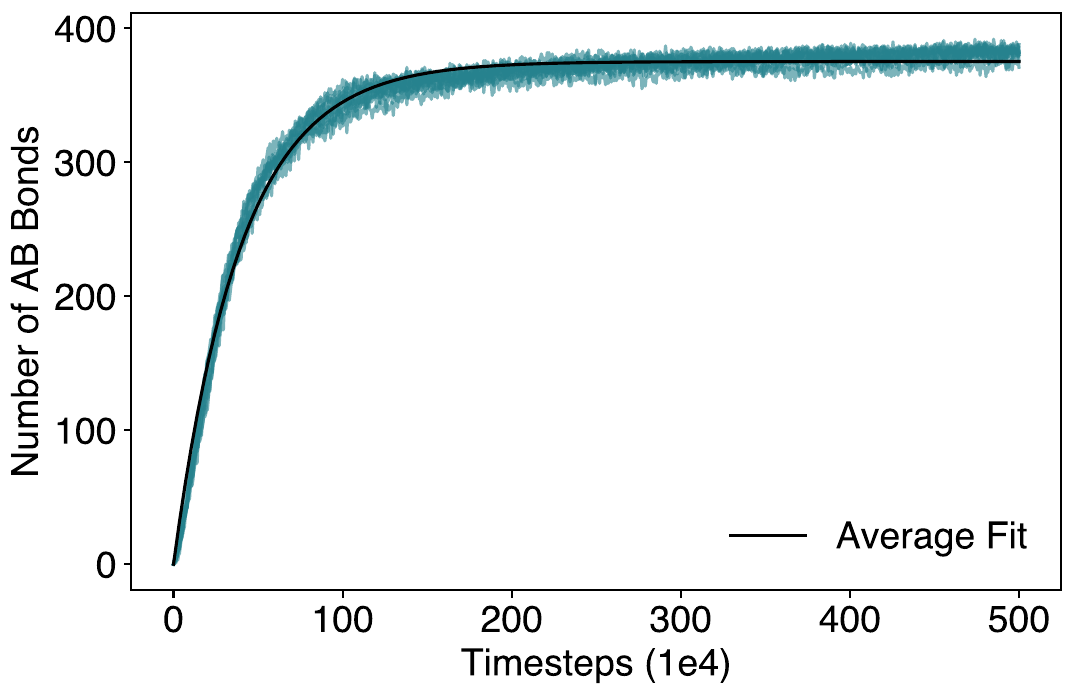}%
    \caption{\textbf{Exponential fit for the on-target bond formation rate.} Here we plotted the $AB$ bond formation dynamics at $\delta=0.59$ for all 10 independent simulations. The black line shows the exponential fit using the average fitted parameter across the 10 simulations. \label{fit}}%
\end{figure}

\begin{figure}
    \centering
    \includegraphics[width=0.8\textwidth]{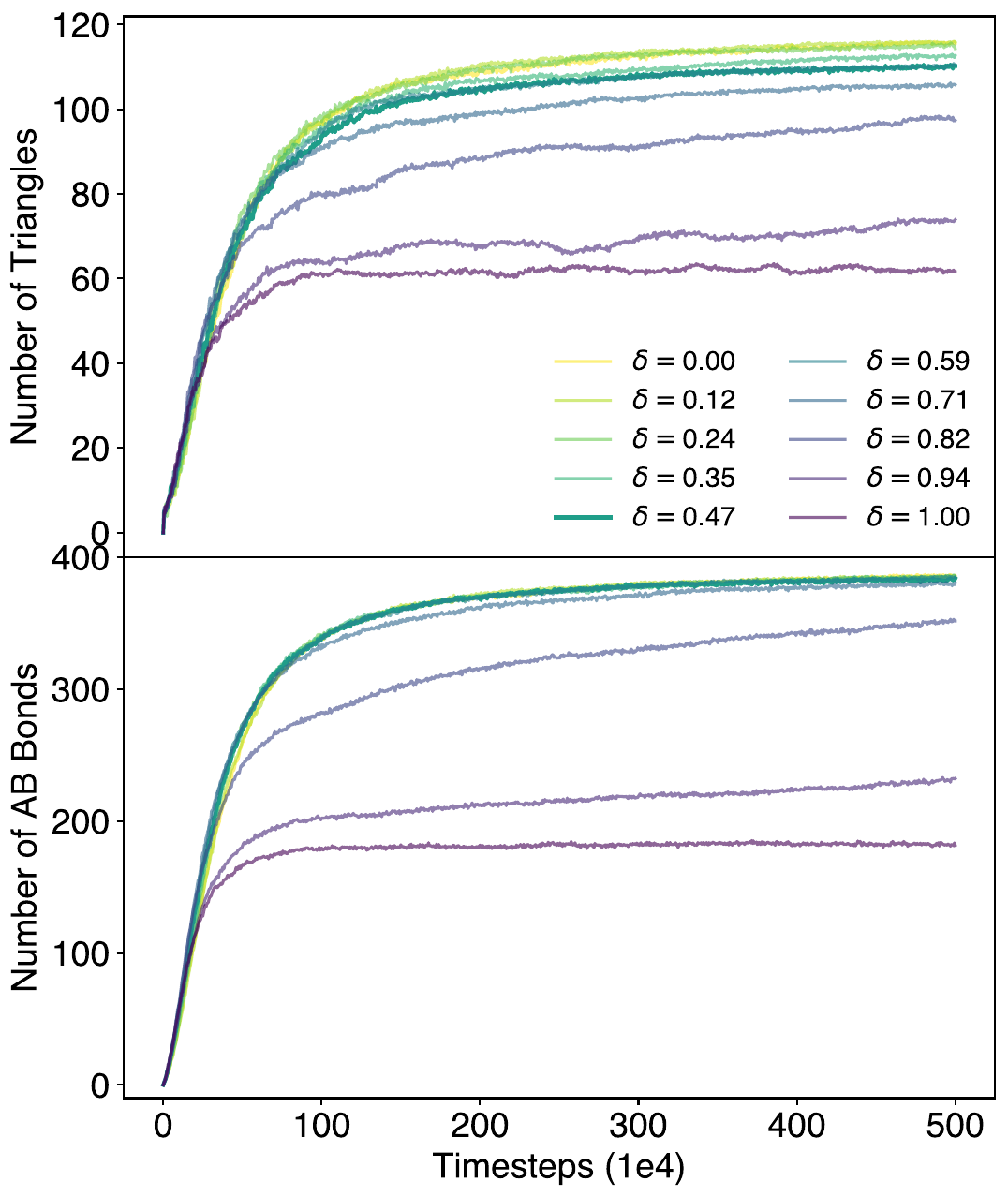}%
    \caption{\textbf{Number of triangle and $AB$ bond formed over $5,000,000$ steps.}\label{triangle}}%
\end{figure}

\begin{figure}
    \centering
    \includegraphics[width=0.8\textwidth]{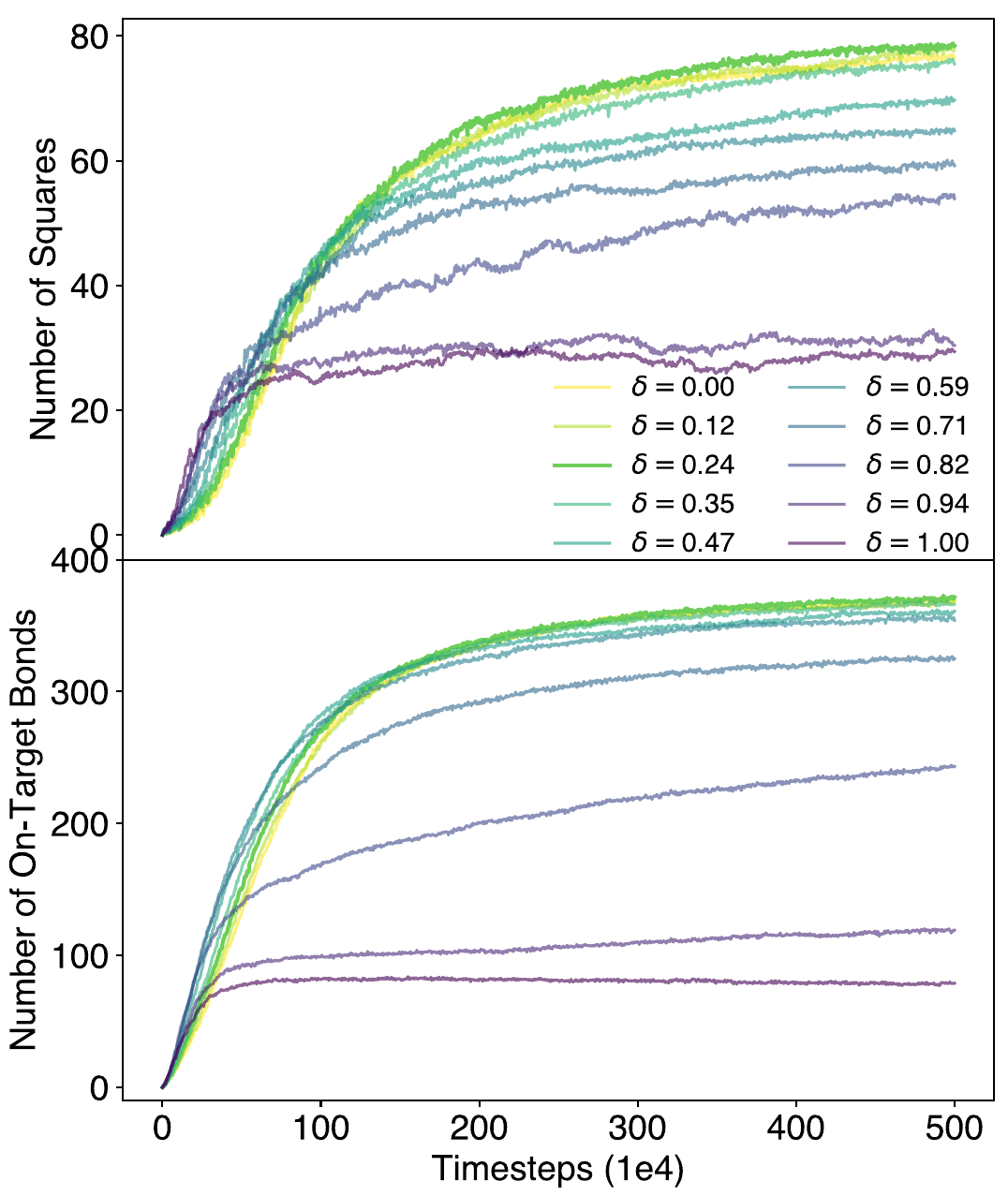}%
    \caption{\textbf{Number of squares and on-target bond formed over $5,000,000$ steps for the 4 patch type system.}\label{multi}}%
\end{figure}

\begin{figure}
    \centering
    \includegraphics[width=0.8\textwidth]{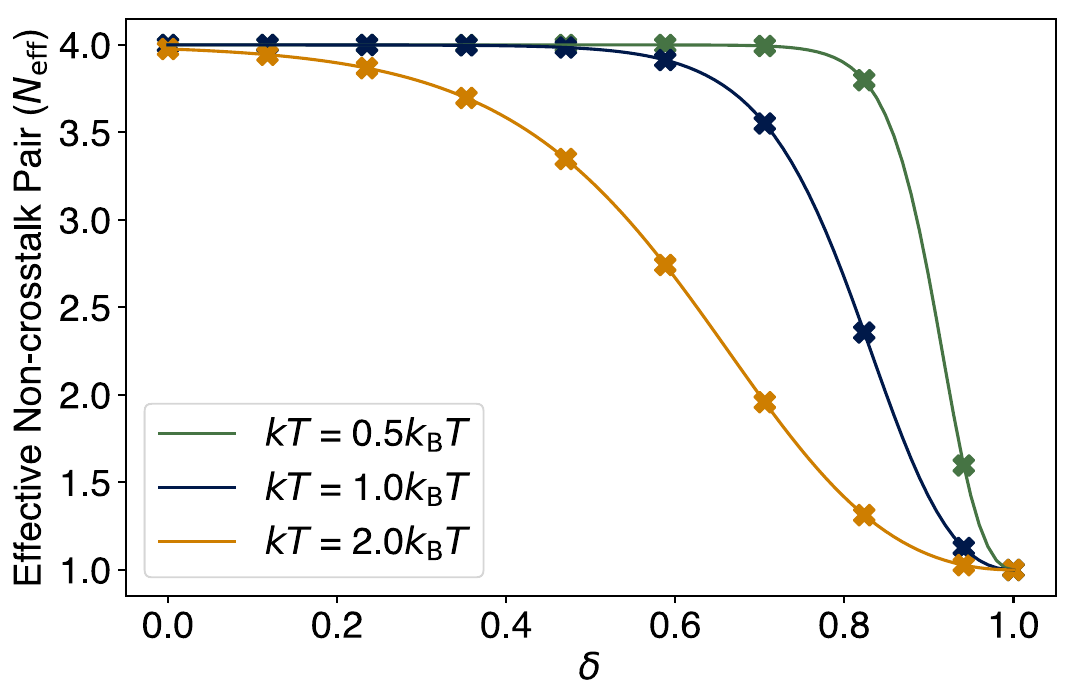}%
    \caption{\textbf{Number of effective non-crosstalk panels as a function of $\delta$ for different temperatures.}\label{info}}%
\end{figure}

In the \SI, we provide five additional figures to accompany the claims in the main text. 
\begin{itemize}
    \item Fig.~\ref{square} shows the number of squares and $AB$ bond formed over the full simulation time of $5,000,000$ steps.
    \item Fig.~\ref{fit} shows the exponential fit for the $AB$ bond formation dynamics.
    \item Fig.~\ref{triangle} shows the number of triangles and $AB$ bond formed over the full simulation time of $5,000,000$ steps.
    \item Fig.~\ref{multi} shows the number of squares and on-target bonds formed over the full simulation time of $5,000,000$ steps for the four-patch system.
    \item Fig.~\ref{info} shows the information capacity of different $\delta$ for different temperatures.
\end{itemize}

